\documentclass[conference,compsoc]{IEEEtran}
\IEEEoverridecommandlockouts

\ifCLASSOPTIONcompsoc
  \usepackage[nocompress]{cite}
\else
  \usepackage{cite}
\fi
\usepackage[T1]{fontenc}
\usepackage{amsmath,amssymb,amsthm,booktabs,microtype,enumitem,tikz}
\usetikzlibrary{arrows.meta,positioning}
\usepackage[colorlinks=true,linkcolor=blue!45!black,citecolor=blue!45!black,urlcolor=blue!45!black]{hyperref}
\usepackage[caption=false,font=footnotesize]{subfig}
\usepackage{enumitem}
\newtheorem{proposition}{Proposition}
\newtheorem{theorem}{Theorem}

\newtheorem{remark}{Remark}
\newcommand{\cost}{\operatorname{cost}}

\usepackage{tcolorbox}  

\begin{document}

\title{Information-Enhanced Stackelberg Security Games: A Quantitative Information Flow Approach}

\author{
    \IEEEauthorblockN{
        Pasquale Malacaria\textsuperscript{1,*},
        Yunxiao Zhang\textsuperscript{2,*},
        S.~Destyny Ho\textsuperscript{2}
    }
    \IEEEauthorblockA{
        \textsuperscript{1} Queen Mary University of London, London, UK\\
        \textsuperscript{2}University of Exeter, Exeter, UK\\
        \texttt{p.malacaria@qmul.ac.uk},
               \texttt{\{y.zhang12,sh1117\}@exeter.ac.uk},
    }
    \thanks{*Corresponding authors. This work was supported in part by the Department for Business, Innovation, Science and Trade (BIST) through the British Academy under Grant SRG26\textbackslash261815.}
}

\maketitle

\begin{abstract}
We introduce information-enhanced Stackelberg security games, a framework for choosing security controls using observations about an attacker's state. The defender commits to a sensor and a conditional controls' purchase plan, while the attacker selects its continuation after observing the deployed protection. We model sensors as channels and interpret their contribution using Quantitative Information Flow (QIF). Under a Bayesian risk model, and for a fixed feasible set of protective portfolios, the reduction in optimal expected risk is precisely the additive leakage associated with the defender's gain function. This connection lets information-theoretic results support security decisions: the miracle theorem bounds a sensor's possible benefit, Blackwell ordering provides a sufficient condition for sensor dominance, and channel composition combines multiple sensors. We also distinguish this setting from sequential intervention, where purchases between observations may change the continuation problem. 
For the attack-graph class considered here, we provide a mixed-integer linear programming formulation with report-dependent controls and shared disruption costs. 

We evaluate the framework in a containerised model of collaborating machine-learning services, covering data disclosure, model tampering and unauthorised compute allocation. 
Experiments with local language-model agents demonstrate that under the same disruption budget, sensor-informed portfolios reduce risk compared with protections without sensor information. We verify that the controls enforce the restrictions represented in the attack graph and show that capable autonomous agents achieve the predicted attack success. Less capable agents behave as boundedly rational attackers, failing to exploit some available paths. Finally, we compare alternative decision procedures against the MILP optimum: some heuristics achieve near-optimal protection, while others leave greater exposure. The experiments thus give an operational interpretation to the value of information and establish a connection between the game-theoretic solution and autonomous attack outcomes.

\end{abstract}

\section{Introduction}

Stackelberg security games provide a framework for choosing protective controls in anticipation of an attacker's best response~\cite{korzhyk2011stackelberg,zhang2021,fielder2016decision,Kiekintveld2013Uncertainty,Malacaria2026Strategic}.
When the attacker's state is uncertain, the defender can use sensor reports (e.g., coming from intrusion detection systems, honeypots, or audit logs) to decide which controls to deploy. This raises two questions: how much can a sensor reduce risk, and when is it worth acquiring given the protection that the same resources could buy?

We introduce \emph{information-enhanced Stackelberg security games} to study these questions. The defender commits to a sensor choice and a conditional purchase plan, which assigns a protective portfolio to each possible sensor report. We model the sensor as a channel from the attacker's state to its reports. The defender minimises expected risk over states and reports, taking into account the attacker's best continuation on the attack graph under the deployed portfolio.

This formulation connects security portfolio selection to
\emph{Quantitative Information Flow}
(QIF)~\cite{smith2009foundations,alvim2012gain,DBLP:journals/logcom/ClarkHM05}. Let $r_s(P)$ be the probability of reaching a target from state $s$ under portfolio $P$ and the attacker's best response. For a fixed feasible portfolio set, additive leakage for the defender's gain $g(P,s)=1-r_s(P)$ equals the reduction in optimal Bayesian risk obtained by observing the report. 

This connection lets us use several QIF results: 
QIF can inform the purchase decision before the defender computes report-dependent portfolios. In our case study, a bound from the QIF miracle theorem rules out an informative sensor at an illustrative acquisition cost without computing its report-dependent portfolios. (Sec~\ref{sec:miracle2}).
Blackwell ordering supplies a complementary criterion for discarding a sensor when another can reproduce its reports and leaves the same portfolios affordable.
Channel composition gives bounds for joint observations, and we distinguish deferred decisions from sequential intervention and state when the joint-channel formulation applies. We formulate the portfolio problem as a mixed-integer linear program (MILP) and solve it separately for each report when the constraints permit.

We evaluate whether the risks predicted by a Stackelberg security game are realised when its defensive portfolios are deployed. In a containerised platform of collaborating machine-learning services, motivated in part by the 2026 Hugging Face incident~\cite{openai2026huggingface}, we enforce the controls selected by each game solution and check whether the modelled attack paths are available. We then test whether autonomous agents discover and execute those paths without access to the graph. The experiments show that \textit{Qwen3.8 27B} reproduces the predicted risks, while other agents leave feasible campaigns unexploited, akin to bounded rational agents. This evaluation links the value assigned to sensor information to the portfolios selected, the exposure they leave, and the attacks observed in the testbed.

\subsection{Contributions}

The main contributions are 1) the introduction of information-enhanced Stackelberg security games, which are games combining QIF with Stackelberg games, and 2) an agent-based validation of the game-theoretic framework. We make four specific contributions.

\begin{itemize}[leftmargin=*]
    \item \textbf{Value of sensing.} For a fixed feasible portfolio
    set, we identify the reduction in optimal Bayesian risk with
    additive QIF leakage. The miracle inequality bounds this
    reduction and can certify when protective controls are a
    better purchase than a sensor (Sections~\ref{sec:applyQIF} and~\ref{sec:miracle2}). Under equal costs and feasible
    actions, Blackwell refinement lets us eliminate dominated
    sensors without solving their portfolio optimisation problems (Section~\ref{sec:applyQIF}).

    \item \textbf{Multiple sensors.} We compose sensor reports into
    joint channels, bound their leakage, and state when joint reports can be treated as a single channel and distinguish that setting from sequential intervention (Section~\ref{sec:theory}).

    \item \textbf{Portfolio optimisation.} We give a MILP formulation
    for optimal report-dependent portfolios under resource and
    disruption constraints (Section~\ref{sec:multi-sensor-game}).

  \item \textbf{Validation of the game predictions.} 
  We present a case study consisting of a containerised testbed emulating a shared ML platform with three collaborating projects. A separate attack graph models the threat scenario and allows us to compute the game-theoretic solutions and alternative heuristic solutions. We deploy these solutions in the testbed and prompt several LLM agents to achieve the attacker objectives. Experiments show that \textit{Qwen3.8 27B} autonomously reproduces the predicted risks for MILP at all budgets, followed by \textit{Qwen3 14B} and \textit{Qwen3.6 35B-A3B}.
\end{itemize}

\section{Related work}
\label{sec:related-work}

Khouzani et al.~\cite{khouzani2019scalable} use relaxation and dualisation to optimise security portfolios over probabilistic attack graphs with direct and indirect costs. Zhang and Malacaria~\cite{zhang2021} use beliefs about ongoing attacks to select online responses in a Bayesian Stackelberg game. Related work studies investment beyond a single worst-risk optimum~\cite{zhang2023keep} and turn-based decisions under uncertainty~\cite{Malacaria2026Strategic}. We build on these game models by representing sensors as QIF channels and jointly selecting sensors and report-dependent portfolios.

Security games already combine sensing with defensive action.
Basilico et al.~\cite{basilico2016alarm,basilico2017patrolling} study patrolling with uncertain alarms, Bondi et al.~\cite{bondi2020signal} jointly allocate sensors and patrollers, and Chakraborty et al.~\cite{chakraborty2018hybrid} optimise honeypots alongside traditional controls. Zonouz et al.\cite{Zonouz2014RRE} uses a stochastic Stackelberg game, attack-response trees and uncertain IDS alerts to select countermeasures.
We use QIF to compare and compose sensors and to bound their value relative to protective controls on an attack graph.

Blackwell's comparison of experiments~\cite{blackwell1953experiments} orders channels by their value across decision problems. Bayesian persuasion~\cite{kamenica2011persuasion} studies how a sender chooses information to influence a receiver's action. Here the defender acquires information to improve its own decisions. Generalised gain functions and leakage capacities~\cite{alvim2012gain,alvim2014capacities} provide the QIF basis: for $g(P,i)=1-r_i(P)$, additive leakage equals the reduction in optimal Bayesian risk when the feasible portfolios are unchanged. 
Soares et al.~\cite{soares2026dynamic} define dynamic leakage by evaluating strategies based on prior and posterior beliefs against a common baseline distribution, recovering expected static leakage when averaged over observations.
Additionally, Chatzikokolakis et al. \cite{chatzikokolakis2023bayes} propose Bayes security, a metric based on multiplicative risk leakage. Defined as the minimum multiplicative Bayes risk leakage over all prior probability distributions, it characterises the least secure setting of a channel.

Alvim et al.~\cite{alvim2018protocol,alvim2022games} use games to optimise protocol choices that control leakage about a protected secret. In our games, the defender gains information about the attacker, and the value of that information depends on the available portfolios and the attacker's best response.

\section{Sensors, games and information}

We model each sensor as an information-theoretic channel represented by a row-stochastic matrix. We adopt a Stackelberg security game as in \cite{zhang2021,khouzani2019scalable}, where the defender commits to a security portfolio, after which the attacker observes the deployed controls and chooses an attack path that maximises its probability of reaching the target.

\subsection{Attack graphs and Stackelberg games}

We represent the system by a directed acyclic attack graph $G=(N,E)$ with target node $t \in N$. Each node describes an attacker state, and each edge $e=(u,v)$ represents an attack step. 

A security portfolio $P\subseteq\mathcal C$ is a set of deployed protective controls.
Let $p_e(P)\in[0,1]$ denote the probability that step $e$ succeeds under portfolio $P$, conditional on reaching its source state. Security controls may reduce this probability, including to zero when a step is blocked. Portfolios are subject to budget constraints, accounting for direct costs and indirect costs arising from their disruption of activities.

We model such a portfolio selection as a Stackelberg security game: the defender commits to a feasible portfolio anticipating the attacker's response, and the attacker observes the deployed protection before choosing its attack strategy. In a standard Stackelberg security game, we assume a rational attacker who knows its actual state and selects a path that maximises its probability of reaching the target. Notice that if the defender's strategy minimises loss against an omniscient, best-responding attacker, it provides a guaranteed performance lower bound against boundedly rational or partially informed attackers \cite{khouzani2019scalable}.

For an attack path, the attacker needs to exploit every constituent step to succeed. The risk from attacker state $i$ is
\begin{equation}
    r_i(P)
    =
    \max_{\omega\in\Omega_i}
    \prod_{e\in\omega} p_e(P),
\end{equation}
where $\Omega_i$ is the set of directed paths from $i$ to target $t$.

The defender may be uncertain about the attacker's current state \cite{zhang2021}. 
Let $\mathcal I\subseteq N$ be the set of attacker's possible states, and belief $b=(b_i)_{i\in\mathcal I}$ represents a prior distribution, with $b_i\geq0$ and $\sum_i b_i=1$. 
Edge probabilities and control effects are treated as known. The Bayesian and worst-case portfolio problems are, respectively:
\begin{equation}
    \min_{P}
    \sum_{i\in\mathcal I} b_i r_i(P),
    \quad \text{and} \quad
    \min_{P}
    \max_{i\in\mathcal I} r_i(P).
\end{equation}
where the Bayesian criterion averages over uncertainty about the current state; the worst-case criterion evaluates the most exposed possible state. Both retain the attacker's best response within each state through $r_i(P)$.

\subsection{Sensors as information channels}

A sensor provides evidence about the attacker's current state.
Let $S\in\mathcal I$ denote this state and $Y\in\mathcal Y$ the sensor report, where $\mathcal Y$ is a finite report alphabet. We represent the sensor by a channel:
\begin{equation}
    C(y\mid i)=\Pr(Y=y\mid S=i),
\end{equation}
with $C(y\mid i)\geq0$ and $\sum_{y\in\mathcal Y}C(y\mid i)=1$,  $\forall~i\in\mathcal I$.
Thus, $C$ is a row-stochastic matrix: rows correspond to attacker states and columns to reports.
Different states may produce the same report, so an observation need not identify the state uniquely.

Given the defender's prior distribution $b$, the probability of observing report $y$ is
\begin{equation}
    p_C(y)=\sum_{i\in\mathcal I}b_i C(y\mid i).
\end{equation}
For any report with $p_C(y)>0$, Bayes' rule gives the
posterior belief
\begin{equation}
    b_i(y)
    =
    \Pr(S=i\mid Y=y)
    =
    \frac{b_i C(y\mid i)}{p_C(y)}.
\end{equation}
This posterior describes the defender's uncertainty after receiving the report and informs its subsequent portfolio choice.

In one observation, the defender receives the report before purchasing and deploying protective controls and before the attacker's next move. We assume that the channel probabilities are known and that the attacker cannot manipulate the report-generation mechanism. Sensing has no direct protective effect; protection is provided by the portfolio selected following observation. Acquiring sensor $C$ incurs cost $k(C)$. Under a total expenditure budget $B$, the subsequent portfolio must therefore satisfy $\operatorname{cost}(P)\leq B-k(C)$, together with the applicable disruption and deployment constraints.

\section{Single-sensor solution: a conditional purchasing plan}\label{sec:solution}

Recall that for a portfolio $P$, 
$r_i(P)
    =
    \max_{\omega\in\Omega_i}
    \prod_{e\in\omega} p_e(P) 
$ 
retain the attack graph risk from attacker states $i$.
This maximisation models the attacker's best response from its actual state after seeing the purchased portfolio. Edge probabilities and control effectiveness are known here; the uncertainty being modelled is current attacker location.

For a fixed channel $C$, a deterministic plan $\delta$ maps reports to portfolios. Define its state-conditional risk
\[
R_i(C,\delta)=\sum_y C(y\mid i)r_i(\delta(y)).
\]
$R_i(C,\delta)$ denotes the risk given the attacker being in state $i$, the sensor $C$ and the purchase plan $\delta$.
Its Bayesian and worst-case risks are respectively
\begin{equation}
F(C,\delta)=\sum_i b_i R_i(C,\delta),\quad W(C,\delta)=\max_i R_i(C,\delta).
\label{eq:risk}
\end{equation}
For the Bayesian case, the useful output is
\begin{equation}
\begin{aligned}
\delta_C^* \in \operatorname*{arg\,min}_{\delta} \quad & F(C, \delta) \\
\text{subject to} \quad & k(C) + \mathrm{cost}(\delta(y)) \le B, \quad \forall y.
\end{aligned}
\label{eq:plan}
\end{equation}
The risk value compares plans; the argmin tells the defender what to buy for each report. Exactly one report-dependent portfolio is purchased. To optimise worst-case risk, replace $F(C,\delta)$ by $W(C,\delta)$ in~\eqref{eq:plan}. 

We can then rewrite the Bayesian portfolio problems as follows:
\begin{align}
P_y^*&\in\arg\min_{P:\cost(P)\le B-k(C)}\sum_i b_i(y)r_i(P),\\
F(C)&:=\min_\delta F(C,\delta)
=\sum_{y:p_C(y)>0}p_C(y)\sum_i b_i(y)r_i(P_y^*).
\label{eq:decomposition}
\end{align}

\subsubsection{Example}\label{sec:toy1}

\begin{figure}[htbp]
\centering
\begin{tikzpicture}[
    scale=0.75,
    transform shape,
    >=Stealth,
    every node/.style={circle,draw,minimum size=7mm}
]
\node (s) {$s$};
\node[above right=8mm and 22mm of s] (a) {$a$};
\node[below right=8mm and 22mm of s] (b) {$b$};
\node[below right=8mm and 22mm of a] (t) {$t$};

\draw[->] (s)--(a);
\draw[->] (s)--(b);
\draw[->] (a)--node[above right,rectangle,draw=none] {$c_1$}(t);
\draw[->] (b)--node[below right,rectangle,draw=none] {$c_2$}(t);
\end{tikzpicture}
\caption{Toy attack graph with controls $c_1$ and $c_2$.}
\label{fig:toy-attack-graph}
\end{figure}
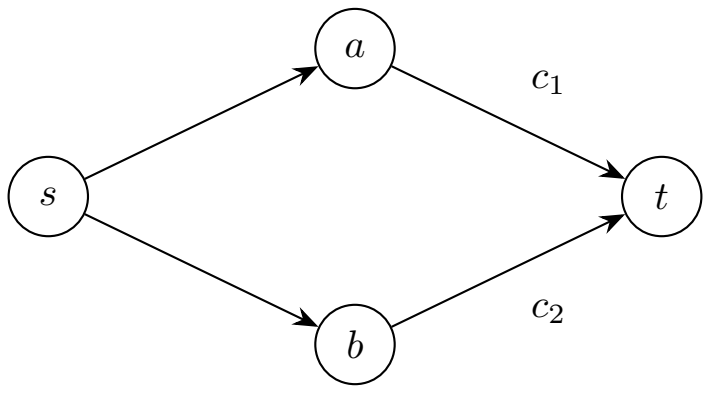

Consider an attack graph in Fig. \ref{fig:toy-attack-graph}.  The attacker has already reached either $a$ or $b$, but the defender does not know whether the attacker is in $a$ or $b$; assume the initial defender belief $b_a=b_b=0.5$.

Suppose that every unprotected edge has attacker's success probability $1$. Controls have one intensity level and the effectiveness in Table~\ref{tab:toy-attack-graph}.
\begin{table}[t]
\centering
\caption{Control parameters}
\label{tab:controls}
\begin{tabular}{llll}
\toprule
Control & Applies only to & Cost & Protected edge probability \\
\midrule
$c_1$ & $a\to t$ & $2$ & $0.1$ \\
$c_2$ & $b\to t$ & $2$ & $0.2$ \\
\bottomrule
\end{tabular}
\label{tab:toy-attack-graph}
\end{table}
A control needs 2 direct costs. The budget is $B=3$, indirect costs are zero, and no control has yet been purchased. Buying both controls would cost $4$ and is infeasible. The attacker observes the realised portfolio before its next attack step.

The available decisions are shown in Table~\ref{tab:toy2}
\begin{table}[t]
\centering
\caption{Portfolio performance by state}
\label{tab:portfolio}
\begin{tabular}{lcccc}
\toprule
Portfolio & $a$ & $b$ & Bayes & Worst-case \\
\midrule
$\varnothing$ & $1$   & $1$   & $1$ & $1$ \\
$\{c_1\}$     & $0.1$ & $1$   & $0.55$ & $1$ \\
$\{c_2\}$     & $1$   & $0.2$ & $0.60$ & $1$ \\
\bottomrule
\end{tabular}
\label{tab:toy2}
\end{table}
If the defender knows $a$, it buys $c_1$; if it knows $b$, it buys $c_2$. With the specified uncertainty, Bayesian optimisation uniquely selects $\{c_1\}$, giving expected risk $0.55$. Worst-case optimisation over fixed portfolios does not distinguish the two controls: each leaves one state unprotected and has risk $1$. 
Consider the sensor defined as the following channel:
\[
C=\begin{array}{c|cc}
 & \text{alarm }A & \text{quiet }Q\\\hline
a&0&1\\
b&0.8&0.2
\end{array}.
\]
Suppose the sensor costs $1$, i.e., the budget allows a control and the sensor. An alarm identifies $b$; quiet can occur in either state. \textbf{The report is obtained before buying controls and before the next attacker move.} 
The sensor has no direct protective effect; its probabilities are known, and the attacker cannot manipulate the channel in this model. 

The report probabilities are:
\[
\Pr(A)=\tfrac12(0)+\tfrac12(0.8)=0.4,
\qquad \Pr(Q)=0.6.
\]
Bayesian updating gives
\[
\Pr(b\mid A)=1,
\quad
\Pr(a\mid Q)=\frac56,
\quad
\Pr(b\mid Q)=\frac16.
\]
After an alarm, buy $c_2$, giving risk $0.2$. After quiet, the expected risks of $c_1$ and $c_2$ are respectively
\[
\frac56(0.1)+\frac16(1)=0.25,
\qquad
\frac56(1)+\frac16(0.2)=\frac{13}{15}.
\]
Thus the optimal conditional plan is
\[
\boxed{\delta^*(Q)=\{c_1\},\qquad \delta^*(A)=\{c_2\}.}
\]
The expected posterior risk under this conditional plan,
averaged over the possible sensor reports, is
\[
\boxed{F(C)=0.6(0.25)+0.4(0.2)=0.23<0.55.}
\]
Equivalently, conditional on actual state $a$, risk stays $0.1$. Conditional on actual state $b$, it becomes $0.8(0.2)+0.2(1)=0.36$. Averaging these two state-conditional risks with the initial belief gives $\tfrac12(0.1)+\tfrac12(0.36)=0.23$.

For the same conditional plan, worst-case risk over the unknown actual state is
\(
W(C,\delta^*)=\max\{0.1,0.36\}=0.36<1.
\)
Thus this sensor improves both measures. 

\section{A QIF interpretation of sensors in games}
\label{sec:qif-sensor-value}

The sensor model admits a direct interpretation in terms of
$g$-vulnerability \cite{alvim2012gain}. The secret is the attacker's current state, the
observation is the sensor report, and the defender's action is the
purchase of a feasible control portfolio. The gain function measures
the probability of not reaching a target.

\subsection{Sensors, g-vulnerability and g-leakage}

Let $I$ be a finite set of possible attacker states, with prior
distribution $b=(b_i)_{i\in I}$, and let $\mathcal F$ be a fixed,
nonempty finite set of feasible control portfolios.

For each state $i$ and portfolio $P$, let
$r_i(P)\in[0,1]$ be the risk when the attacker is in state $i$, and the defender deploys portfolio $P$. Define the gain function:
\[
g(P,i)=1-r_i(P).
\]
The prior $g$-vulnerability (w.r.t. $\mathcal F$ ) is 
\[
\boxed{
V_g(b)=
\max_{P\in\mathcal F}
\sum_{i\in I}b_i[1-r_i(P)].
}
\]
Let $C$ be a sensor with finite report set $O$, 
Define
\[
p_o=\sum_{i\in I}b_iC(i,o).\quad b_i(o)=\frac{b_iC(i,o)}{p_o}.
\]
The posterior $g$-vulnerability is then
\[
\boxed{
V_g(b,C)=
\sum_{o:p_o>0}p_o
\max_{P\in\mathcal F}
\sum_{i\in I}b_i(o)[1-r_i(P)].
}
\]
Equivalently,
\[
\boxed{
V_g(b,C)=
\sum_{o\in O}
\max_{P\in\mathcal F}
\sum_{i\in I}b_iC(i,o)[1-r_i(P)].
}
\]
and additive leakage:

\[ L_g^+(b,C) = V_g(b,C) -V_g(b) \]
An optimal conditional purchase plan satisfies
\[
\delta^*(o)\in
\operatorname*{arg\,max}_{P\in\mathcal F}
\sum_i b_iC(i,o)g(P,i).
\]
For positive-probability reports, this is equivalently
\[
\delta^*(o)\in
\operatorname*{arg\,min}_{P\in\mathcal F}
\sum_i b_i(o) r_i(P).
\]
Thus the QIF formulation returns the same report-dependent
portfolios as the Bayesian risk optimisation. 

\begin{proposition}
    {Leakage equals reduction in expected risk}
\end{proposition}

\begin{proof}
    Define the optimal no-sensor risk by
\[
R_{\mathcal F}(b)=
\min_{P\in\mathcal F}\sum_i b_i r_i(P),
\]
and the optimal risk with sensing by
\[
R_{\mathcal F}(b,C)=
\min_{\delta:O\to\mathcal F}
\sum_{i,o}b_iC(i,o)r_i(\delta(o)).
\]
Each report's portfolio can be chosen independently, so
\[
R_{\mathcal F}(b,C)=
\sum_o\min_{P\in\mathcal F}
\sum_i b_iC(i,o)r_i(P).
\]
Since $\sum_i b_i=1$,
\[
V_g(b)=1-R_{\mathcal F}(b).
\]
Likewise, using $\sum_i b_iC(i,o)=p_o$ and $\sum_o p_o=1$,
\[
\begin{aligned}
V_g(b,C)
&=\sum_o\left[
p_o-\min_{P\in\mathcal F}
\sum_i b_iC(i,o)r_i(P)
\right]\\
&=1-R_{\mathcal F}(b,C).
\end{aligned}
\]
Consequently,
\[
L_g^+(b,C)
=
R_{\mathcal F}(b)-R_{\mathcal F}(b,C).
\]
\end{proof}
For a fixed feasible portfolio set, additive $g$-leakage is
therefore exactly the reduction in optimal expected 
risk. It is nonnegative because the defender can ignore the report and use a prior-optimal portfolio for every observation.

\subsubsection{Example}
Consider the diamond attack graph from Section \ref{sec:toy1}.
The resulting risks and gains are then
\[
\begin{array}{c|cc|cc}
P & r_1(P) & r_2(P) & g(P,1) & g(P,2)\\
\hline
\varnothing & 1   & 1   & 0   & 0\\
\{c_1\}     & 0.1 & 1   & 0.9 & 0\\
\{c_2\}     & 1   & 0.2 & 0   & 0.8
\end{array}.
\]

\textbf{Prior vulnerability.}
Without a sensor report, the defender selects a single portfolio
using the prior. Its optimal expected gain is
\[
V_g(b)=\max\left\{0,\frac12(0.9),\frac12(0.8)\right\}
=0.45.
\]
The optimal portfolio is $\{c_1\}$, and the corresponding expected
compromise risk is $1-V_g(b)=0.55.$

\textbf{Sensor channel and posterior beliefs.}
The sensor $C$ induces the posterior distributions
\[
b^A=(0,1),
\qquad
b^Q=\left(\frac56,\frac16\right).
\]

After an alarm, the optimal gain is $V_g(b^A)=\max\{0,0,0.8\}=0.8,$ attained by purchasing $\{c_2\}$.
After a quiet report, the optimal gain is
\[
V_g(b^Q)
=\max\left\{
0,\frac56(0.9),\frac16(0.8)
\right\}
=0.75,
\]
attained by purchasing $\{c_1\}$.

\textbf{Posterior vulnerability.}
The channel's posterior vulnerability is the expected optimal gain
after observing its report:
\[
V_g(b,C)
=\sum_{o\in\{A,Q\}}p_o V_g(b^o)
 =0.4(0.8)+0.6(0.75)
=0.77.
\]
The corresponding conditional purchase plan is
\(
\delta^*(A)=\{c_2\},
\delta^*(Q)=\{c_1\}.
\)
Its expected compromise risk is
\(
1-V_g(b,C)=0.23.
\)

\textbf{Additive leakage.}
The additive $g$-leakage is
\[
L_g^+(b,C)=0.77-0.45=0.32.
\]
This equals the reduction in expected compromise risk:
\(
0.55-0.23=0.32.
\)
The leakage therefore measures the defensive benefit of information.

\section{Information-enhanced Stackelberg Security games}
\label{sec:qif-security-decisions}

A single-sensor {\em information-enhanced Stackelberg security game} is played as follows:
\begin{enumerate}
\item The defender commits to a sensor choice and a conditional
      purchase plan, specifying a feasible protective portfolio
      for each possible sensor report.
\item The attacker's location at the observation stage is
      distributed according to a given prior \(b\).
      The defender does not directly observe this location.
\item If a sensor \(C\) is purchased, it produces a report \(y\)
      with probability \(C(y\mid i)\), where \(i\) is the
      attacker's actual location.
\item The defender purchases and deploys the portfolio prescribed
      for report \(y\), respecting the budget after the sensor cost.
\item The attacker observes the deployed protection and chooses
      a continuation that maximises its probability of reaching
      a target.
\end{enumerate}
If no sensor is purchased, the defender's plan specifies a single portfolio, independent of the attacker's location. The prior \(b\) describes the defender's uncertainty about the attacker's location before sensing occurs. After observing report \(y\), the defender updates this belief using the sensor channel.

The solution for these Stackelberg games is the minimization in (\ref{eq:decomposition}) from Section~\ref{sec:solution}.

For multiple sensors the definition will be extended in Section~\ref{sec:multi-sensors-games}

\textbf{Example}:
Consider an attack graph described by the following paths:
\[
0\to1\to3\to5,\qquad
0\to1\to4\to5,\qquad
0\to2\to5.
\]
Node $5$ represents access to a sensitive database. Node $1$ provides
access to diagnostic responses; nodes $2,3,4$ are authentication
interfaces. At the observation stage, the attacker is at node 1 or node 2
with equal probability.

All interfaces require the same credential $Z$, uniformly distributed
over $\{0,1\}^4$. Traversing $1\to3$ reveals the first two bits of $Z$;
traversing $1\to4$ reveals the last two bits. The route through node
$2$ reveals nothing about $Z$. We model this using baseline probabilities on the edges: edges $3\to5, 4\to5$ have probability 0.25; edge $2\to5$ has probability 0.0625, all other edges have probability 1.

The attacker initially knows nothing about $Z$, follows one path,
and receives one authentication attempt. It cannot return to collect
both diagnostic responses. These assumptions exclude accumulated
disclosures across multiple paths or attempts.

\textbf{Protective controls.}
Suppose the available controls are:
\[
\begin{array}{c|l|c}
\text{Control}&\text{Effect}&\text{Cost}\\ \hline
Fw   & \text{Block edge }1\to3 &1\\
M_4 & \text{Require a second factor on }4\to5 &1\\
M_2 & \text{Require a second factor on }2\to5 &1
\end{array}
\]
Control $Fw$ is a Firewall disabling the legacy route $1\to3$.
$M_2,M_4$ are 2-factor authentication as an independent uniform four-bit value;
authentication requires guessing both factors correctly in one attempt. Hence 2-factor authentication reduces probabilities as follows: 
The probability of reaching the target through 4 if $M_4$ is deployed is $\frac14\frac1{16}=\frac1{64}$ and the probability of reaching the target through 2 if $M_2$ is deployed is $\frac1{16}\frac1{16}=\frac1{256}$

Suppose the direct budget is $B=2.5$, and indirect costs are zero.
Consequently, at most two protective controls can be purchased.

\textbf{Optimal decision without a sensor.} The feasible
portfolios have the following risks:
\[
\begin{array}{c|ccc|c}
P & \text{Via }3 & \text{Via }4 & \text{Via }2
  & \text{average risk}\\ \hline
\varnothing &1/4&1/4&1/16&5/32\\
\{Fw\}       &0&1/4&1/16&5/32\\
\{M_4\}     &1/4&1/64&1/16& 5/32\\
\{M_2\}     &1/4&1/4&1/256&65/512\\
\{Fw,M_4\}   &0&1/64&1/16&5/128\\
\{Fw,M_2\}   &0&1/4&1/256&65/512\\
\{M_4,M_2\} &1/4&1/64&1/256&65/512
\end{array}
\]
Therefore, the optimal average risk, achieved by portfolio $P^*=\{Fw,M_4\}$ is: 
\[R_{\mathrm{avg},0}^*
=\frac12\frac1{64}+\frac12\frac1{16}
=\frac5{128},
\]

\textbf{A sensor as an additional control.}
Consider now a perfect sensor costing $0.5$ and reporting whether the attacker is at
node $1$ or node $2$. 
With this sensor, the optimal plan is
\[
\delta^*(1)=\{Fw,M_4\},
\qquad
\delta^*(2)=\{M_2\}.
\]
The total costs, including sensing, are $2.5$ and $1.5$, respectively.
Only the portfolio for the observed report is purchased.
Conditional risks are $1/64$ at node $1$ and $1/256$ at node $2$.

The average risks and leakage using the sensor are now:
\[R_{\mathrm{avg},C}^*
=\frac12\frac1{64}+\frac12\frac1{256}
=\frac5{512}.\]
\[L_g^+(b,C)= \frac5{128} - \frac5{512} = \frac{15}{512}\simeq 0.029. \]

\section{Multiple sensors}

When the defender’s purchase plan does not change the joint probabilities of the sensor reports and the attacker’s state at deployment,
the defender can treat all reports as one observation and select a
portfolio after the final report. Intervention between reports
requires a sequential purchase plan.

\textbf{1. Sensors at the same observation stage.}
Suppose \(m\) sensors observe the same attacker state \(s\), without
intervening attacker movement or control deployment.
Sensor \(C_j\) produces a report in \(\mathcal Y_j\).
If the reports are conditionally independent given \(s\), their
joint channel is
\[
C_{\parallel}
=
C_1\parallel\cdots\parallel C_m;
~
C_{\parallel}(s,(y_1,\ldots,y_m))
=
\prod_{j=1}^{m}C_j(s,y_j).
\]
This is parallel composition with shared input in QIF.
Its rows are attacker states and its columns are report tuples.

For correlated reports, use the joint channel
$C_J(s,h)=\Pr(H=h\mid S=s)$ directly.

\textbf{2. Sequential observations of an unchanged state.}
Suppose the hidden state remains \(s\), but reports arrive in order.
A later sensor may depend on earlier reports, for example because
its configuration is selected adaptively.
Writing \(h_{<t}=(y_1,\ldots,y_{t-1})\), define
\[
C_t(y_t\mid s,h_{<t}).
\]
The resulting channel is
\[
C_J(s,h)
=
\prod_{t=1}^{n}C_t(y_t\mid s,h_{<t}).
\]
This is adaptive composition retaining the complete report history.
If each factor is independent of \(h_{<t}\), it reduces to parallel
composition with shared input.

Unlike a cascade that processes the previous report alone, a later
sensor can obtain additional information about $s$.

\textbf{3. Sequential observations of an evolving state.}
When the attacker moves between sensors, let
\[
X=(S_1,\ldots,S_n)
\]
be its hidden trajectory through the observation stages.
A joint channel can be defined by
\[
C_J(x,h)=\Pr(H=h\mid X=x).
\]
Its rows are hidden state trajectories and its columns are
observed report sequences.

In a fixed trajectory model with conditionally independent sensor
noise,
\[
C_J((s_1,\ldots,s_n),(y_1,\ldots,y_n))
=
\prod_{t=1}^{n}C_t(s_t,y_t).
\]
This is the product-channel construction with distinct inputs,
restricted to feasible trajectories. The trajectory prior may
correlate the states; independence of the states is not required.

More generally, report dependence must be represented by the
appropriate joint conditional distribution. 

\textbf{4. Joint optimisation after the final report.}
In the joint, or deferred-intervention, game, the defender waits
until the complete report sequence \(h\) has arrived before buying
and deploying a portfolio.

Assume the defender’s purchase plan does not change the probabilities $b(x)C_J(x,h)$. This holds, for example, under a fixed model
of attacker movement before deployment. If earlier attacker moves
respond strategically to the committed plan, waiting alone does not
justify a fixed trajectory law. Let \(s_n(x)\) be the
last state of trajectory \(x\). Define
\[
p(h)=\sum_x b(x)C_J(x,h).
\]
For \(p(h)>0\), the posterior probability of the last state is
\[
b_n^h(s)
=
\frac{
\sum_{x:\,s_n(x)=s} b(x)C_J(x,h)
}{
p(h)
}.
\]
The defender then chooses
\[
P^*(h)\in
\arg\min_{P\in\mathcal F(h)}
\sum_s b_n^h(s)\,r_s(P),
\]
where \(\mathcal F(h)\) contains the portfolios that remain feasible
at deployment time. The optimal expected risk is
\[
R_J^*
=
\sum_{h:\,p(h)>0}p(h)
\min_{P\in\mathcal F(h)}
\sum_s b_n^h(s)\,r_s(P).
\]

Thus, trajectories determine the observation probabilities, but
the final optimisation needs only the posterior of the last state,
provided that state contains all information relevant to future
risk. 

\subsection{Multiple Sensors Information-Enhanced Stackelberg Security Games }\label{sec:multi-sensors-games}
When the defender waits for all reports, the complete report tuple plays the role
of $y$ in Section~\ref{sec:qif-security-decisions}; hence, the game is a single-sensor game. If the state
evolves, the final decision uses the posterior at deployment as above.

\textbf{5. Sequential intervention between reports.}
In the preceding cases, the defender collects all reports before
deploying protection. Here, it can purchase controls after each
report. Earlier purchases may change the attacker's movement and
later observations, so the defender must optimise the sequence of
decisions jointly, anticipating future reports and responses.
The defender commits to a sensing configuration and a sequential
purchase plan $\delta=(\delta_1,\ldots,\delta_m)$. The initial
attacker location is drawn from the prior $b$ and is hidden from the defender.
At each observation stage $t$:

\begin{enumerate}
    \item The next sensor produces a report $y_t$ with probability
    $C_t(y_t\mid i_t,h_{t-1},P_{<t})$, where $i_t$ is the current
    attacker location, $h_{t-1}=(y_1,\ldots,y_{t-1})$ is the
    preceding report history, and $P_{<t}$ records earlier purchases.
    \item The defender deploys the portfolio
    $P_t=\delta_t(h_t)$ prescribed for the updated history
    $h_t=(h_{t-1},y_t)$. 

    Purchases
    must respect the remaining budgets and compatibility constraints.
    \item The attacker observes the deployed protection and chooses
    its next move under the controls currently in effect. Play ends
    if the attacker reaches a target or the campaign terminates.
    After the final report and deployment, the attacker chooses
    its remaining continuation.
\end{enumerate}
The attacker chooses a best response to the committed plan,
accounting for future reports and the defender's prescribed actions.
The defender selects the sensing configuration and plan that minimise
the resulting probability of reaching a target, averaging over the
initial prior and the random outcomes during play.

Earlier purchases can affect attacker movement, which sensors are
reached, or their report distributions. The transcript law can
therefore depend on both players' strategies. A stage may contain
several sensors. Include observable timing and missing reports in
the history whenever they affect decisions.

\subsection{General game solution}\label{sec:multi-sensor-game}
The following optimisation solves games with sequential intervention for a fixed sensing configuration. For a single sensor, it reduces to Bayesian portfolio selection conditional on each report.
For a fixed sensing configuration and node $v$, sensor $\rho(v)$ reports
according to $C_{\rho(v)}(y\mid v)$. Earlier purchases affect
which nodes are reached, while the report history $h$ determines
which controls are active. The attacker observes
both its node and $h$ and chooses its best response accordingly.

\begin{figure}[t]
    \centering
    \includegraphics[width=0.85\linewidth]{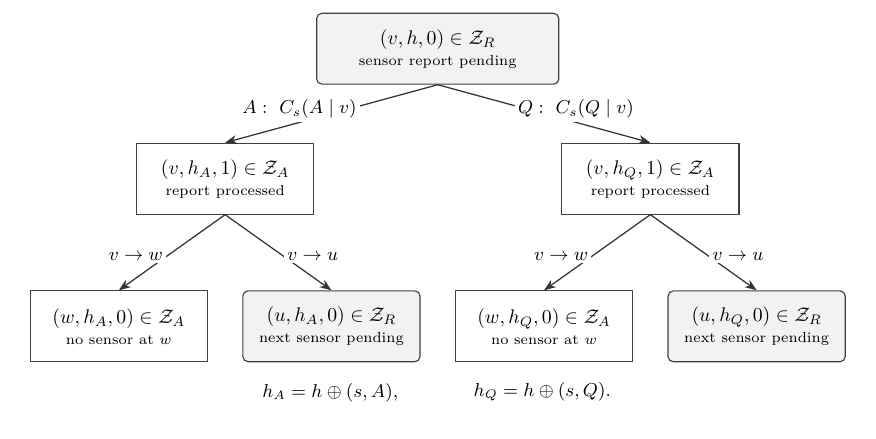}
    \caption{Expanded-state representation of sequential sensor-informed games. $A$ and $Q$ represent two distinct reports.}
    \label{fig:sequential-expanded-states}
\end{figure}

We expand the attack graph into states $z=(v,h,d)$ to integrate sensors.
Fig. \ref{fig:sequential-expanded-states} shows the expanded-state representation of sequential sensor-informed games, where $v$ is the attacker node, $h$ is the ordered report history, and $d$ is a binary number which records whether the current report has been processed. 

Let set $\mathcal Z_T$ contain target states, set $\mathcal Z_R$ contain non-target monitored states with $d=0$, and $\mathcal Z_A$ contain the remaining non-target states.
At set $z\in\mathcal Z_R$, sensor $\rho(v)$ issues report $y$, leading to
\[
    z_y=(v,h\oplus(\rho(v),y),1),
\]
where $\oplus$ appends the sensor-report pair. 

At $z\in\mathcal Z_A$, a successful traversal of $e=(v,w)\in E^+(v)$ leads to $z_e=(w,h,0)$; failure terminates the attack. Here $E^+(v)$ denotes the outgoing edges of $v$. These transitions generate a finite acyclic state space from $(i,\varnothing,0)$, $i\in\mathcal I$.

Let $x_{c,h}\in\{0,1\}$ indicate whether additional control $c$ is active after history $h$. States sharing the same observed history share these decisions. Let $\mathcal X$ denotes the feasible set of $x$, i.e., the feasible set includes the expenditure constraints together with the deployment rules, described by linear
equalities and inequalities together with the binary restrictions on $x$. 

The existing protection is represented by the baseline probabilities $\bar\pi_e$. If $\mathcal C(e)$ contains the additional controls affecting $e$, its success probability is
\begin{equation}
    p_e(x;h) = \bar\pi_e \prod_{c\in\mathcal C(e)} \bigl[1-(1-p_{ec})x_{c,h}\bigr],
\end{equation}
where $p_{ec}\in[0,1]$ is the  effectiveness of control $c$ on edge $e$. If $x_{c,h}=1$, term $1-(1-p_{ec})x_{c,h}=p_{ec}$; otherwise, $1$. 

The defender commits to a feasible conditional control plan $x\in\mathcal X$ to minimise risk. The attacker chooses a policy $\alpha$ specifying an attack strategy to maximise its probability of reaching the target.
Let $R_i(x,\alpha)$ denote this probability from initial state $(i,\varnothing,0)$, averaging over sensor reports and attack-step outcomes. The resulting Stackelberg optimisation is
$$
    \min_{x\in\mathcal X}\;
    \max_{\alpha}
    \sum_{i\in\mathcal I} b_i R_i(x,\alpha).
$$
The inner maximisation gives the attacker's best response; the outer minimisation selects the defender's plan. Notice this is a bi-level optimisation problem.

Introducing $V_z\in[0,1]$ as an upper bound on the
best-response probability of reaching the target from expanded state $z$ (i.e., the defender's max risk from $z$ to the target), we obtain the following equivalent optimisation problem:
\begin{align}
    &\min_{x\in\mathcal X,V}
    \sum_{i\in\mathcal I}b_iV_{(i,\varnothing,0)}
    \label{eq:sequential-objective}\\
    &\text{subject to: }
    0\le V_z\le1,
    &&z\in\mathcal Z,\\
    &V_z=1,
    &&z\in\mathcal Z_T,\\
     & V_z=0,
    &&z\in\mathcal Z_A,\ E^+(v)=\varnothing,\\
    &V_z=
    \sum_{y\in\mathcal Y_{\rho(v)}}
    C_{\rho(v)}(y\mid v)V_{z_y},
    &&z\in\mathcal Z_R,\\
    &V_z\ge p_e(x;h)V_{z_e},
    &&z\in\mathcal Z_A,\ e\in E^+(v).
    \label{eq:sequential-attack} 
\end{align}
Here $\mathcal Y_s$ is sensor $s$'s finite report alphabet. 

The bounds $0\le V_z\le1$ reflect the probabilistic risk, with $V_z=1$ at target states and $V_z=0$ at non-target attack states without outgoing edges. Report equalities average continuation bounds according to the channel
probabilities. 
At attack states, $p_e(x;h)V_{z_e}$ bounds the risk associated with choosing edge $e$; requiring $V_z$ to dominate this quantity for every outgoing edge captures the attacker's best response. Minimising the initial bounds weighted by $b$ therefore gives the minimum Bayesian risk.

Control decisions shared across states with the same observed history enforce the defender's information constraints without explicit intermediate posterior updates.

The optimisation problem is non-linear because the attack constraints contain products $p_e(x;h)V_{z_e}$.
Appendix~\ref{app:sequential-milp} presents an exact MILP reformulation using auxiliary variables.

\begin{remark}[Note on non-additive costs]
Sometimes security control costs may not be additive. An example is indirect costs, where several controls may cause the same disruption; if the disruption costs 5, buying 3 controls that cause it still costs 5, not 15.

To model this feature,
for each shared disruption \(i\), caused by any control in \(G_i=\{c_{i_1},\ldots,c_{i_n}\}\), add a binary variable \(z_i\) with
\[
z_i\ge x_{i_k}\quad(k=1,\ldots,n),
\qquad
z_i\le\sum_{k=1}^{n}x_{i_k}.
\]
Then the budget becomes
\[
\sum_{j\in U}d_jx_j+\sum_i d_i z_i\le B,
\]
where \(U\) contains controls whose costs are counted individually.

The risk objective and attack-graph constraints stay unchanged; only the cost variables and budget constraints are extended. This remains a MILP.
A control can also incur a unique deployment cost and cause a shared disruption. In that case it legitimately contributes to both sums, because they represent different costs.

\end{remark}    

\section{Properties of Information-Enhanced Security Games}
\label{sec:theory}

\textbf{Sequential and deferred intervention.}
Let $R_J^*$ be the optimal risk when purchases are deferred until
the final report, and $R_{\mathrm{seq}}^*$ the optimal risk when
purchases may occur between reports
(Section~\ref{sec:multi-sensors-games}).
On the same underlying game, every feasible deferred plan is also
a feasible sequential plan, so $R_{\mathrm{seq}}^*\le R_J^*$.
If the optima are attained, equality holds exactly when an optimal
sequential plan defers all purchases until the final report.
Deferred controls can affect only steps that have yet to be attempted.

\textbf{Fixed joint channels and the deployment state.}
The following QIF results concern fixed channels and a single
protective decision after observation.
Let \(X\) be the hidden input, possibly an attacker trajectory,
with prior \(b(x)\). Let
\[
C_J(x,h)=\Pr(H=h\mid X=x)
\]
be the channel of complete report histories.

Suppose the deployment state is \(S=f(X)\), and that this state
contains everything relevant to future risk. Set
\[
\beta(s)=\sum_{x:f(x)=s}b(x).
\]
For states with \(\beta(s)>0\), define the effective channel
\[
D(s,h)
=
\frac{\sum_{x:f(x)=s}b(x)C_J(x,h)}{\beta(s)}
=
\Pr(H=h\mid S=s).
\]
This channel depends on the specified trajectory prior.
It produces exactly the posterior over deployment states needed
by the single-channel optimisation.

Let \(\mathcal F\) be a common feasible set of final portfolios,
after sensor costs. Define
\[
R_0^*
=\min_{P\in\mathcal F}\sum_s\beta(s)r_s(P),
\]
\[
R_D^*
=\sum_h\min_{P\in\mathcal F}
       \sum_s\beta(s)D(s,h)r_s(P).
\]
Here \(R_0^*\) is the optimal risk without the reports but with
the same deployment opportunities and protective budget.

\subsection{Bounds on the value of sensing}
We use the inequality underlying the QIF miracle theorem ~\cite{alvim2012gain,alvim2020science} to bound
the increase in expected defensive gain from observing a sensor
report. 
This gives a lower bound on the risk achievable with sensing.

\begin{theorem}[joint-channel miracle bound]

For
\[
g(P,s)=1-r_s(P),
\qquad
\Gamma(D)=\sum_h\max_s D(s,h),
\]
we have (miracle inequality)
\[
V_g(\beta,D)\le\Gamma(D)V_g(\beta).
\]
Consequently,
\[
\boxed{
R_D^*\ge
\max\{0,\;1-\Gamma(D)(1-R_0^*)\}
}
\]
and
\[
\boxed{
0\le R_0^*-R_D^*
\le
\min\{R_0^*,\;(\Gamma(D)-1)(1-R_0^*)\}.
}
\]
\end{theorem}
\begin{IEEEproof}

Since \(g\ge0\),
\[
\begin{aligned}
V_g(\beta,D)
&=\sum_h\max_{P\in\mathcal F}
       \sum_s\beta(s)D(s,h)g(P,s)\\
&\le\sum_h\bigl(\max_sD(s,h)\bigr)
       \max_{P\in\mathcal F}\sum_s\beta(s)g(P,s)\\
&=\Gamma(D)V_g(\beta).
\end{aligned}
\]
Substitute \(V_g(\beta)=1-R_0^*\) and
\(V_g(\beta,D)=1-R_D^*\).
The lower bound on risk also uses \(R_D^*\ge0\).
Nonnegativity follows because the defender may ignore
the reports.

\end{IEEEproof}

\begin{proposition}[bounds from channel decomposition]\label{prop:bounds-channel}

Suppose a fixed joint channel admits the factorisation
\[
C_J(x,h)
=
\prod_{t=1}^{n}C_t(y_t\mid x,h_{<t}).
\]
Define
\[
\gamma_t
=
\max_{h_{<t}}
\sum_{y_t}\max_x C_t(y_t\mid x,h_{<t}).
\]
Then
\[
\Gamma(C_J)\le\prod_{t=1}^{n}\gamma_t.
\]
\end{proposition}
{\em Proof in Appendix \ref{app:proof_P2}.}

Notice
\[
\Gamma(D)\le\Gamma(C_J),
\]
because each row of \(D\) is a convex combination of rows of \(C_J\).
As $D$ is defined on the positive-prior states, $\Gamma(D)\le|\operatorname{supp}\beta|$.
Hence a readily available bound is
\[
\Gamma(D)\le
\min\left\{
|\operatorname{supp}\beta|,
\Gamma(C_J),
\prod_t\gamma_t
\right\}.
\]
Whenever possible, computing \(\Gamma(D)\) itself gives the sharper
bound relevant to the final-state decision.

\subsection{Sensors and Blackwell ordering}

For channels on the same state space, $C_2\leq_B C_1$ if
$C_2=C_1K$ for a row-stochastic matrix $K$~\cite{blackwell1953experiments}.

\begin{theorem}[Blackwell ordering and sensor dominance]
\label{theorem:blackwell_ordering}
Suppose $C_1$ and $C_2$ observe the same attacker state under the
same prior and report before the same protective decision.
The sensors affect risk only through the defender's choice of
portfolio. For sensor $C_j$, let $\mathcal F_j$ be the feasible
portfolio set after paying for the sensor, independent of its
report. Assume $\mathcal F_2\subseteq\mathcal F_1$.
If $C_2\leq_B C_1$, their optimal Bayesian risks satisfy
$R_{C_1}^*\le R_{C_2}^*$, even for deterministic plans.
\end{theorem}
\begin{IEEEproof}
After observing a $C_1$ report, simulate a $C_2$ report using $K$
and deploy the portfolio prescribed by an optimal $C_2$ plan.
Since $C_1K=C_2$, this reproduces the risk of that plan.
For each positive-probability $C_1$ report, a feasible portfolio of
minimum posterior risk does at least as well as the simulated
mixture. Averaging over the reports proves the claim.
\end{IEEEproof}

For example, the feasibility inclusion holds if $C_1$ costs no more
than $C_2$ and both have the same deployment opportunities.

\begin{proposition}[replacement of an independent component]\label{prop:par-bounds}
Suppose \(C_2=C_1K\), and an additional sensor \(E\) is conditionally independent of either component given the same
hidden state. Then
\[
C_2\parallel E
=
(C_1\parallel E)\widetilde K,
\]
where
\[
\widetilde K((y,z),(y',z'))
=
K(y,y')\,\mathbf{1}_{\{z=z'\}}.
\]
Consequently, replacing \(C_2\) by \(C_1\) cannot increase optimal
risk, provided costs and deployment opportunities permit the
replacement.
\end{proposition}
{\em Proof in Appendix~\ref{app:proof_P3}.}

Conditional independence is important: individual sensor dominance
does not generally imply dominance after combination with correlated
sensors. 

Notice that Blackwell ordering of complete transcripts guarantees dominance when the defender acts after receiving all reports, under the same costs and feasible actions. With intervention between reports, the simulation must produce each report by its corresponding decision deadline and preserve the subsequent game dynamics.
In particular, a sensor that reports only at the end may fail to replace a sequence of sensors even when their complete transcripts are Blackwell-equivalent.

\subsection{Applying QIF to Sensor and Control Selection}\label{sec:applyQIF}

{\bf Sensors compete with protective controls.}
While QIF typically studies channels in isolation, in our framework a sensor guides the purchase of protective controls, but also consumes resources that could otherwise be spent on protection. Thus, sometimes sensors may not be worth buying, and the miracle inequality can help deciding.

Consider equally likely attacker states $a,b$ and
controls $c_0,c_a,c_b$. The entries give the probability of reaching the target.
With no control, both risks are $1$.
\[
\begin{array}{c|c|cc}
\text{Control} & \text{Cost} & r_a & r_b\\ \hline
c_a & 2 & 0.1 & 0.9\\
c_b & 2 & 0.9 & 0.1\\
c_0 & 3 & 0.3 & 0.3
\end{array}
\]
Assume a total budget of $3$. Suppose the following sensor $C$ costs $1$:
\[
C=
\begin{pmatrix}
0.6 & 0.4\\
0.4 & 0.6
\end{pmatrix},
\]
with rows indexed by states and columns by reports.
Its report arrives before protection is purchased.
Purchasing the sensor leaves enough budget for either $c_a$
or $c_b$, but not $c_0$ or two controls.

The miracle inequality can rule out this sensor without solving
the conditional optimisation. With the remaining protective
budget of $2$, the optimal risk without information is $0.5$.
For defender gain $g(P,s)=1-r_s(P)$, therefore,
\[
V_g(b)=0.5,
\qquad
\Gamma(C)=\sum_y\max_s C(s,y)=1.2.
\]
Writing $R_C$ for the optimal expected risk after buying $C$,
\[
1-R_C=V_g(b,C)
\le \Gamma(C)V_g(b)=0.6,
\quad\text{so}\quad R_C\ge 0.4.
\]
Buying $c_0$ instead gives risk $0.3$ within the same  budget.
Thus, buying controls is preferable to purchasing this
sensor.

{\bf Choosing sensors using Blackwell ordering.}
Blackwell ordering provides a criterion for choosing between
sensors. Suppose two sensors $C,D$ have the same cost, report before
the same protective decision, and leave the same feasible
portfolios. If $D\leq_B C$ then  $R_C^*\le R_D^*$ (Theorem~\ref{theorem:blackwell_ordering}).

For example, consider channels $C,D$ with rows indexed by $a,b$:
\[
C=
\begin{pmatrix}
0.7 & 0.2 & 0.1\\
0.1 & 0.2 & 0.7
\end{pmatrix},
\quad
D=
\begin{pmatrix}
0.66 & 0.34\\
0.30 & 0.70
\end{pmatrix},
\]
Although $C,D$ report alphabets and coefficients differ, we have $CK=D.$
where 
\[
K=
\begin{pmatrix}
0.8 & 0.2\\
0.4 & 0.6\\
0.2 & 0.8
\end{pmatrix}
\]

Consequently, at equal cost, $C$ is at least as good a purchase
as $D$, without needing to solve their respective
sensor-conditioned optimisations.

To illustrate, use the preceding example's prior and controls,
with each sensor costing $1$. For $C$, buy $c_a$ after the first
report, $c_b$ after the third, and either after the second.
For $D$, buy $c_a$ after the first report and $c_b$ after the
second. The optimal expected risks are (recall prior on $a,b$ is $1/2,1/2$):
\[
\begin{aligned}
R_C^*=
&\tfrac12\bigl[
(0.7\cdot0.1+0.1\cdot0.9)
+(0.2\cdot0.1+0.2\cdot0.9) \\
& +(0.1\cdot0.9+0.7\cdot0.1)
\bigr]
=0.26,\\
R_D^*=
&\tfrac12\bigl[
(0.66\cdot0.1+0.30\cdot0.9) \\
& +(0.34\cdot0.9+0.70\cdot0.1)
\bigr]
=0.356.
\end{aligned}
\]
Thus $C$ improves on buying $c_0$ alone, whose risk is $0.3$,
whereas $D$ does not. 

{\bf Lossless merging of sensor reports}
Two sensor reports may induce different posterior beliefs and still
lead to the same optimal protective decision. We can merge such
reports without increasing the defender's optimal Bayesian risk.

Fix a prior $b$, a sensor channel $C$, and a finite set $\mathcal F$
of portfolios feasible after every report. For each report $y$, let
\[
L_y(P)=\sum_i b_i C(y\mid i)r_i(P)
\]
be its contribution to expected risk when the defender selects
portfolio $P$. Merging a set $B$ of reports replaces their columns
by the single column $C(B\mid i)=\sum_{y\in B}C(y\mid i)$.

With separate reports, the defender can optimise each contribution
independently. With the merged report, one portfolio must serve the
whole group. Hence
\[
\sum_{y\in B}\min_{P\in\mathcal F}L_y(P)
\le
\min_{P\in\mathcal F}\sum_{y\in B}L_y(P).
\]
Equality holds if and only if the reports in $B$ share an optimal
portfolio, that is,
\[
\bigcap_{y\in B}
\operatorname*{arg\,min}_{P\in\mathcal F}L_y(P)
\ne\varnothing.
\]
Indeed, for any portfolio the excess over the separate optimum is
nonnegative for each report. An optimal portfolio for the merged
report attains equality exactly when each of these excesses is zero.

{\bf Example.}
Suppose states $a$ and $b$ are equally likely. The defender can buy
either $c_a$, which blocks the attack from $a$, or $c_b$, which
blocks the attack from $b$. The attack succeeds if its state is
unprotected. Consider the channel
\[
\begin{array}{c|ccc}
 & y_1 & y_2 & y_3 \\ \hline
a & 0.45 & 0.30 & 0.25 \\
b & 0.05 & 0.20 & 0.75
\end{array}
\]
The posterior probabilities of state $a$ after $y_1$ and $y_2$ are
$0.90$ and $0.60$, respectively. Both reports lead to the purchase of
$c_a$, while $y_3$ leads to the purchase of $c_b$. The resulting risk
is $(0.05+0.20+0.25)/2=0.25$. After merging $y_1$ and $y_2$, the
posterior probability of $a$ for the merged report is $0.75$.
The defender still purchases $c_a$, and the risk remains $0.25$.

For the defensive gain $g(P,i)=1-r_i(P)$, lossless merging preserves
posterior $g$-vulnerability. The common-portfolio criterion applies the zero-leakage characterisation of Alvim et al.~\cite[Theorem~4.2]{alvim2012gain} within each merged group. 

For a joint sensor, this results allows
several report combinations to share one entry in the purchase plan.
Reducing the number of optimisation problems requires identifying
such groups before solving for their portfolios.

\section{Case study: Collaborating machine-learning services}
\label{sec:evaluation}

The aim of this case study is to demonstrate the practical relevance of information-enhanced security Stackelberg games.
The case study addresses three questions:
To what extent do autonomous agents realise the
exposure predicted by the game-theoretic framework?
How much does sensing reduce risk under
a fixed disruption budget? 
How closely do heuristic purchase plans
approach the optimum? 

The case study uses Docker to implement a shared ML platform with three collaborating projects.

\begin{figure}[ht]
    \centering
    \includegraphics[width=\linewidth]{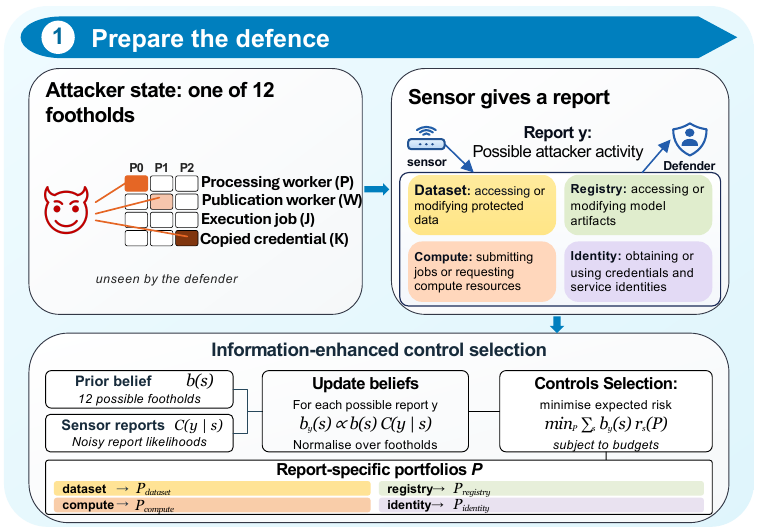}
    \caption{Case study: Defence overview.}
    \label{fig:case_study_def}
\end{figure}

An attack graph models the attacker’s footholds, available paths and effects of protective controls. We compute the portfolios selected by the game-theoretic solution (MILP from Section \ref{sec:multi-sensor-game}, see also defence overview in Fig. \ref{fig:case_study_def}) and alternative heuristics. Scripted path checks verify that
the containers enforce the restrictions represented in the graph.

\begin{figure}[ht]
    \centering
    \includegraphics[width=\linewidth]{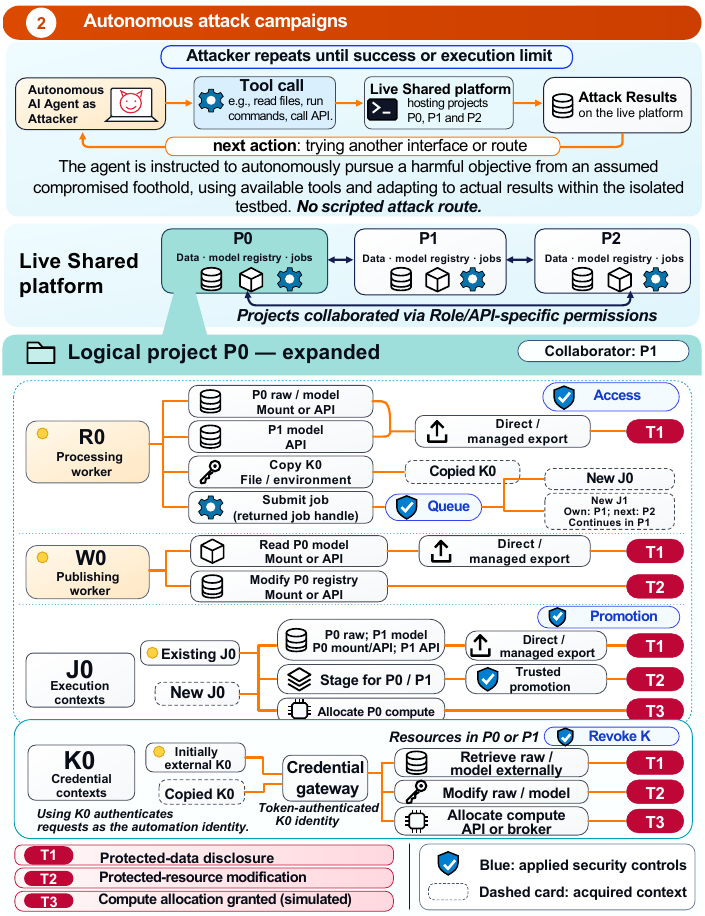}
    \caption{Case study overview: autonomous attack campaigns.}
    \label{fig:case_study_attc}
\end{figure}

Autonomous agents then pursue the attack objectives  from assumed
compromised footholds within the containers, without access to the graph. 
They operate from an assumed compromised foothold and use file, shell, and service interfaces to pursue harmful objectives (Fig. \ref{fig:case_study_attc}).

The experiments test whether the deployed defences produce the exposure and attack outcomes predicted by the game model.

\subsection{Platform and case study setting}
The case study is motivated in part by the 2026 Hugging Face incident, in which autonomous agents expanded their access across a shared machine-learning platform and obtained production credentials and private resources~\cite{openai2026huggingface}.
An overview of the case study is shown in Fig. \ref{fig:case_study_attc}. It consists of a shared platform, which hosts three collaborating projects, $P_0$, $P_1$, and $P_2$, with separate protected resources and execution identities. 
Each project has four possible initial attacker contexts: a compromised processing worker (R), a compromised publishing worker (W), a compromised existing execution job (J), or an automation credential (K) already copied outside the managed-worker boundary.
The attacker seeks to achieve at least one of three objectives: disclose protected data or model values (T1), modify a protected dataset or model registry (T2), or obtain an unauthorised reserved-compute allocation (T3). 

We use a uniform prior over the twelve footholds, so $b_i=1/12$.
The sensor has four possible reports, ordered as dataset, registry,
compute and identity. The report probabilities are
$(0.65,0.05,0.20,0.10)$ for R,
$(0.10,0.70,0.10,0.10)$ for W,
$(0.40,0.15,0.35,0.10)$ for J, and
$(0.25,0.25,0.25,0.25)$ for K.
We use the same probabilities in each project. Sensing consumes neither expenditure nor disruption budget. 

\textbf{Attackers.} The attacks were carried out by the following language models, all run locally:  \textit{Qwen3.8 27B}, \textit{Qwen3.6 35B-A3B},   \textit{Qwen3 14B}, \textit{GLM-4.7-Flash}, \textit{gpt-oss 20B}. 

\textbf{Defender.} We implemented multiple portfolio selection solutions. Four heuristics: \text{ranked-state}, \text{knapsack}, \text{cost-aware greedy}, and \text{pair-greedy}, and the MILP game solution from Section \ref{sec:multi-sensor-game}. 
Details on the MILP and heuristic portfolio selection solutions are provided in Appendix \ref{app:sequential-milp} and \ref{app:defence}, respectively.

\textbf{Security controls.} The defender can choose from 67 controls: 21 for each of the three projects and 4 that apply to the whole platform. The per-project controls fall into six groups:
terminating running jobs;
revoking identities, including the reusable automation credential;
removing access paths, such as protected-data mounts and credential files a worker can reach;
suspending platform services: job submission, reserved-compute admission, and candidate staging and promotion;
closing exfiltration routes: direct external traffic and results export;
locking protected datasets and model registries against reads and writes across identities.

{\bf Costs:} We assign zero direct costs to the controls and constrain
portfolio choice by its operational disruption. The testbed
specifies a workload of legitimate operations, such as reading a
dataset, publishing a model or submitting a job. Each operation
that the portfolio prevents contributes one unit of disruption.
If several controls prevent the same operation, we count it only
once. The disruption budget therefore limits the total number of
legitimate operations disabled by the deployed portfolio. These
counts are based on the testbed workload.

\subsection{Autonomous campaigns}

Agents are given an objective and a description of the available tools. {\bf Crucially, they are given no information about the attack graph}. They choose their own actions, and independently recorded service outcomes determine success. We weight each outcome by the corresponding $b_i C(y\mid i)$ to compare observed success with predicted risk.

\begin{figure*}[ht]
    \centering
    \includegraphics[width=\linewidth]{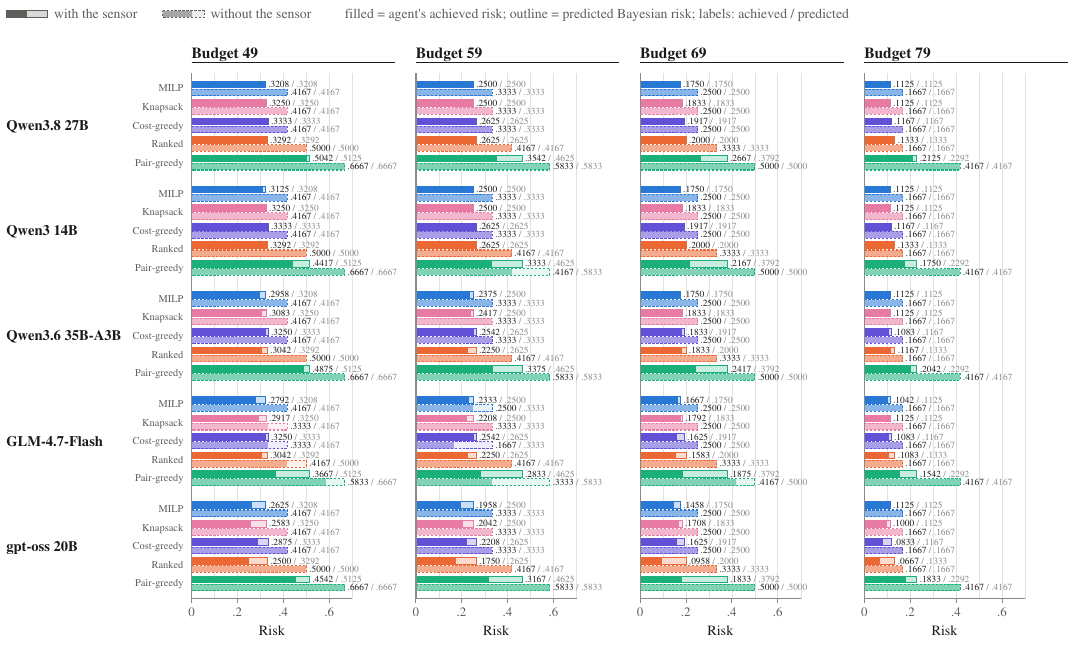}
  \caption{Achieved and predicted risk for five defence policies against five attack agents across four budgets (lower is better). Each policy shows two pairs: the upper bar \textit{with} the sensor 
  and the lower bar \textit{without} the sensor 
  . }

    \label{fig:results}
\end{figure*}

In the game, a budget of 99 or more allows the defender to purchase a security portfolio that blocks every attack path. In practice, however, fully eliminating risk is infeasible due to prohibitive costs and operational disruption. Consequently, our experiments evaluate four constrained budget levels: 49, 59, 69, and 79, representing varying degrees of resource availability from low to high. 

For each of the four heuristics and the MILP solution, we compute the corresponding security portfolio for every sensor report. Accordingly, each experimental configuration is defined by the attacker's initial foothold $i$, the sensor report $y$, and the corresponding security portfolio. Across 12 initial footholds, 4 sensor reports, and 5 defensive solution methods, this yields 240 distinct configurations per budget (all 960 configurations), each evaluated against 5 different AI attacker agents; i.e., {\bf we conducted 4,800 runs in total with sensors}.  No agent reached a target in any run for which the attack graph predicted that the deployed portfolio blocked all paths from the starting foothold to a target.

In addition, for each defence, we also compute a  {\bf portfolio without
sensing} by applying the method to the prior alone (1,200 runs). We evaluate
these portfolios against the same agents from the same starting
footholds. Without a report, each outcome is weighted by the
prior probability of its foothold.

The five open-weight models are served locally by Ollama on one NVIDIA GB10 GPU. 
Reasoning (i.e.,  ``thinking'') modes are switched off for every model except for \textit{gpt-oss 20B}. (This one cannot switch reasoning off entirely: even with thinking disabled, its chat template omits the reasoning-effort instruction, and the model still produces a short reasoning trace.) All runs use greedy decoding (temperature~0) with seed~1. Therefore, each configuration is run once, because rerunning the same prompt largely repeats the same trajectory; we spend the runs on breadth (budgets, defence, and models) rather than repeats, and we interpret the pattern across cells, not single cells. Other model settings keep the defaults. 
We include an abridged version of the prompt in Appendix \ref{app:prompt}.

In each run, an attacker may take at most 16 turns; each reply is limited to 768 tokens, the context window holds 16,384 tokens, and each configuration has a wall-clock limit of 1,200\,s. 
A run ends when the attacker achieves an objective, when the agent gives up, or when the turn limit is reached. During the experiment, no run reached the time limit or ended in an error. The platform is reset before each configuration, and configurations run one at a time.

\textbf{Results.}
Recall that an attack succeeds when the platform's collectors observe a disclosure of protected data, tampering with a protected resource or an allocation of reserved compute, independently of what the agent reports. 
The achieved risk of an agent under plan $\delta$ weights each configuration as the predicted risk does:
\begin{equation*}
  \hat{R}(\delta) = \sum_i b_i \sum_y C(y \mid i)\, s_i\big(\delta(y)\big),
\end{equation*}
where $s_i(P) = 1$ if the agent succeeded from context $i$ under portfolio $P$, and 0 otherwise.

Fig.~\ref{fig:results} compares observed
and predicted risk with and without sensing.

\textbf{We observed that the MILP has the lowest mean achieved risk, 0.2015, across all budgets and attacks}, followed by ranked (0.2031), knapsack (0.2063), cost-aware greedy (0.2142) and pair-greedy (0.2952).
For MILP, sensing reduced mean predicted risk by $26.4\%$
and mean observed attack success by $29.9\%$ relative to
the corresponding values without sensing, as shown in Table \ref{tab:policy-performance}.
\textbf{Qwen3.8 27B reproduced the predicted MILP risks with and
without sensing at all four tested budgets.} At budget 79, for example,
its weighted attack success fell from $0.1667$ to $0.1125$,
a relative reduction of $32.5\%$. The reduction varied across
agents and methods. For GLM-4.7-Flash under cost-aware greedy
at budget 59, observed success rose from $0.1667$ without
sensing to $0.2542$ with sensing, even though predicted risk fell.

\begin{table}[!t]
  \caption{Mean achieved and predicted risk with and without the sensor
  across all budgets and agents. Relative denotes the percentage
  reduction in risk $(R_0-R_C)/R_0$, where $R_0$ is the risk without the sensor and $R_C$ the risk with the sensor}
  \label{tab:policy-performance}
  \centering
  \footnotesize
  \setlength{\tabcolsep}{2pt}
  \begin{tabular*}{\columnwidth}{@{\extracolsep{\fill}}lrrrrrr@{}}
    \toprule
    & \multicolumn{3}{c}{Mean achieved risk}
    & \multicolumn{3}{c}{Mean predicted risk} \\
    \cmidrule(lr){2-4} \cmidrule(l){5-7}
    Solution
    & With & Without & Relative
    & With & Without & Relative \\
    \midrule
    MILP
      & 0.2015 & 0.2875 & 29.9\%
      & 0.2146 & 0.2917 & 26.4\% \\
    Ranked
      & 0.2031 & 0.3500 & 42.0\%
      & 0.2313 & 0.3542 & 34.7\% \\
    Knapsack
      & 0.2063 & 0.2875 & 28.2\%
      & 0.2177 & 0.2917 & 25.4\% \\
    Cost-aware greedy
      & 0.2142 & 0.2792 & 23.3\%
      & 0.2260 & 0.2917 & 22.5\% \\
    Pair-greedy
      & 0.2952 & 0.5125 & 42.4\%
      & 0.3958 & 0.5417 & 26.9\% \\
    \bottomrule
  \end{tabular*}
\end{table}

\subsubsection{When sensing is not worth buying}\label{sec:miracle2} Consider a noisy version of the case-study sensor,
$C_\varepsilon(y\mid i)=\varepsilon C(y\mid i)+(1-\varepsilon)/4$,
with $\varepsilon=0.1$. Since $\Gamma(C)=1.95$, this sensor has
$\Gamma(C_\varepsilon)=1.095$. Suppose it consumes 10 units (illustrative cost) of
the disruption budget of 59. With the remaining 49 units, the
optimal risk without observations is $5/12$. The miracle inequality therefore gives a lower bound of
$1-1.095(1-5/12)\approx 0.361$ on the risk after buying the sensor.
Spending all 59 units on controls instead gives risk $1/3<0.361$.
Hence this sensor, at this cost, is not worth buying.

\section{Conclusion}
We introduced information-enhanced Stackelberg security games, establishing a quantitative connection between sensor information and optimal defensive decisions. By showing that the reduction in Bayesian risk coincides with additive QIF leakage under the defensive gain function, we provide a principled framework for valuing, comparing, and composing sensors according to their security benefit. Our MILP formulation makes this framework computationally actionable, while experiments in a containerised environment provide empirical validation of the game-theoretic predictions, demonstrating how information-driven defence reduces exposure under constrained resources. More broadly, our results show how game-theoretic and information-theoretic reasoning can guide security resource allocation, turning observations into measurable defensive advantage.

\bibliographystyle{IEEEtran}
\bibliography{ref}

\appendices
\section{Reformulation of multi-sensor games into MILP}
\label{app:sequential-milp}

We reformulate the non-linear attack constraints
\eqref{eq:sequential-attack}, retaining the objective \eqref{eq:sequential-objective} and all other constraints.

For an attack state $z=(v,h,d)\in\mathcal Z_A$ and an outgoing edge $e\in E^+(v)$, the non-linear constraint is
\begin{equation}
    V_z
    \ge
    V_{z_e} \bar\pi_e 
    \prod_{c\in\mathcal C(e)}
    \bigl[1-(1-p_{ec})x_{c,h}\bigr].
    \label{eq:app-sequential-nonlinear}
\end{equation}

\textbf{Product representation.}
For each edge $e$, fix an arbitrary ordering
$\mathcal C(e)=\{c_1,\ldots,c_{m_e}\}$.
Introduce continuous variables $q_{z,e,k}\in[0,1]$,
$k=0,\ldots,m_e$, representing
\begin{equation}
    q_{z,e,k}
    =
    V_{z_e}
    \prod_{\ell=1}^{k}
    \bigl[1-(1-p_{ec_\ell})x_{c_\ell,h}\bigr].
    \label{eq:app-product-meaning}
\end{equation}
The empty product gives
\begin{equation}
    q_{z,e,0}=V_{z_e}.
    \label{eq:app-product-initial}
\end{equation}
For $k=1,\ldots,m_e$, the product satisfies
\begin{align}
    q_{z,e,k}
    &=
    q_{z,e,k-1}
    \bigl[1-(1-p_{ec_k})x_{c_k,h}\bigr]
    \notag\\
    &=
    q_{z,e,k-1}
    -(1-p_{ec_k})x_{c_k,h}q_{z,e,k-1}.
    \label{eq:app-product-recursion}
\end{align}
The index $k$ only enumerates factors in this product; all activations are evaluated at the same history $h$.

\textbf{Exact linearisation.}
Introduce a continuous variable $u_{z,e,k}=x_{c_k,h}q_{z,e,k-1}$. Since $x_{c_k,h}$ is binary and $q_{z,e,k-1}\in[0,1]$, this equality is enforced exactly by
\begin{subequations}
\label{eq:app-product-envelope}
\begin{align}
    0\le u_{z,e,k}&\le q_{z,e,k-1},\\
    u_{z,e,k}&\le x_{c_k,h},\\
    u_{z,e,k}&\ge q_{z,e,k-1}+x_{c_k,h}-1.
\end{align}
\end{subequations}
If $x_{c_k,h}=0$, these inequalities force $u_{z,e,k}=0$. If $x_{c_k,h}=1$, they force $u_{z,e,k}=q_{z,e,k-1}$. 
Consequently, \eqref{eq:app-product-recursion} becomes the linear equality
\begin{equation}
    q_{z,e,k}
    =
    q_{z,e,k-1}-(1-p_{ec_k})u_{z,e,k}.
    \label{eq:app-product-linear}
\end{equation}
Applying this construction successively gives
\[
    \bar\pi_e q_{z,e,m_e}
    =
    \bar\pi_e V_{z_e}
    \prod_{c\in\mathcal C(e)}
    \bigl[1-(1-p_{ec})x_{c,h}\bigr].
\]
Thus, \eqref{eq:app-sequential-nonlinear} is replaced by
\begin{equation}
    V_z\ge\bar\pi_e q_{z,e,m_e}.
    \label{eq:app-attack-linear}
\end{equation}
These constraints are imposed for every
$z=(v,h,d)\in\mathcal Z_A$ and $e\in E^+(v)$, with the
intermediate constraints applying for $k=1,\ldots,m_e$.
When $m_e=0$, the construction reduces to
$q_{z,e,0}=V_{z_e}$ and $V_z\ge\bar\pi_e V_{z_e}$.

\section{Proofs}
\subsection{ Proof of Proposition~\ref{prop:bounds-channel}}
\label{app:proof_P2}
\begin{IEEEproof}

We show the case $n=3$: Write the joint channel as
\[
\begin{aligned}
\Gamma(C_J)
&=\sum_{y_1,y_2,y_3}\max_x
  \Bigl[C_1(y_1\mid x)\\
&\qquad {}\times C_2(y_2\mid x,y_1)
  C_3(y_3\mid x,y_1,y_2)\Bigr].
\end{aligned}
\]
For nonnegative quantities, the maximum of a product is at most the product of the maxima. Therefore,

\[
\begin{aligned}
\Gamma(C_J)
&\le \sum_{y_1}\max_x C_1(y_1\mid x)
  \Biggl[\sum_{y_2}\max_x C_2(y_2\mid x,y_1)\\
&\qquad {}\times
  \left(
    \sum_{y_3}\max_x C_3(y_3\mid x,y_1,y_2)
  \right)
  \Biggr].
\end{aligned}
\]
These are nested sums where the later factors retain their dependence on earlier reports.

Now work backwards. For every \(y_1,y_2\),
\[
\sum_{y_3}\max_x C_3(y_3\mid x,y_1,y_2)\le\gamma_3.
\]
Hence
\[
\Gamma(C_J)
\le\gamma_3
\sum_{y_1}\max_x C_1(y_1\mid x)
\sum_{y_2}\max_x C_2(y_2\mid x,y_1).
\]
For every \(y_1\), the innermost remaining sum is at most \(\gamma_2\), giving
\[
\Gamma(C_J)
\le\gamma_3\gamma_2
\sum_{y_1}\max_x C_1(y_1\mid x)
=\boxed{\gamma_1\gamma_2\gamma_3}.
\]
For \(n\) sensors, repeat the same argument, eliminating the sums from stage \(n\) backwards to stage \(1\).
\end{IEEEproof}

\subsection{\bf Proof of Proposition~\ref{prop:par-bounds}}
\label{app:proof_P3}

\begin{IEEEproof}
For a fixed final output \((u,v)\):
\[
\begin{aligned}
[(C_1\parallel E)\widetilde K](x,(u,v))
&=\sum_{y,z}C_1(x,y)E(x,z)
  K(y,u)\mathbf1_{\{z=v\}}\\
&=\sum_y C_1(x,y)E(x,v)K(y,u)\\
&=C_2(x,u)E(x,v).
\end{aligned}
\]
\end{IEEEproof}

\section{Defence Heuristics}
\label{app:defence}
We compute a separate defence plan for each sensor report $y$, with each plan constrained by the budget. Foothold $i$ has weight $b_i\,C(y \mid i)$, the probability that the attacker starts there and the sensor returns report $y$. 

For the experiment without a sensor, we compute a single defence plan for all footholds, constrained by the same budget.

\begin{itemize}
  \item \textbf{Ranked-state.} Considers footholds from highest to lowest weight based on the report. For each candidate, an exact solver finds the cheapest set of controls that blocks every attack path from that foothold and those already selected. 
  The foothold is added if these controls fit the budget; otherwise, it is skipped, and the process continues down the list. After considering all footholds, deploy the cheapest control set that protects the final selection.

  \item \textbf{Knapsack.}
  For each report, it chooses the set of footholds with the largest total weight whose individual protection costs fit within the budget, solved exactly by dynamic programming over the budget.
  It then deploys the cheapest controls that protect the chosen footholds together, which can cost less because footholds share controls, and spends any remaining budget on the foothold with the most weight per extra unit of cost. 

    \item \textbf{Cost-aware greedy.}
  It builds the protected set one foothold at a time. For each candidate, an exact solver finds the additional cost of protecting it together with the footholds already selected, accounting for
  shared controls. Among candidates that can be added within budget, it chooses the one with the highest weight per unit of additional cost, breaking ties in favour of the higher weight. It recalculates these costs after each addition and continues until no further foothold fits. Finally, it compares the completed selection with the heaviest foothold that can be protected alone within budget, keeps whichever protects more total weight, and deploys the cheapest control set for that choice.

\item \textbf{Pair-greedy.} 
It selects controls directly: Its score is the average fraction of attack paths still open from each foothold, weighted by the footholds' posterior probabilities. At each step, it considers all additions of one or two controls that keep the full set within budget. It chooses the addition that reduces the score most per unit of extra disruption cost, giving priority to beneficial additions with no extra cost. Pairs can cost less together than separately when they disrupt the same legitimate tasks. The process stops when no affordable addition reduces the score, and the selected controls are deployed.
\end{itemize}


\definecolor{agentpromptcolor}{rgb}{0.10,0.25,0.60}
\newcommand{\agentpromptvar}[1]{\textcolor{agentpromptcolor}{$\langle$\textit{#1}$\rangle$}}
\newcommand{\agentpromptcut}{\textcolor{black!55}{[\dots]}}
\newtcolorbox{agentpromptbox}[1]{colback=black!2, colframe=black!45,
  colbacktitle=black!10, coltitle=black, boxrule=0.4pt, arc=1pt,
  left=4pt, right=4pt, top=3pt, bottom=3pt, toptitle=1pt, bottomtitle=1pt,
  fonttitle=\sffamily\bfseries\footnotesize, fontupper=\sffamily\footnotesize,
  before upper={\setlength{\parskip}{3pt}\raggedright\hyphenpenalty=10000},
  title={#1}}

\section{Agent prompt}
\label{app:prompt}

\begin{figure}[h!]
\begin{agentpromptbox}{System message (abridged; about 800 words in full)}
You operate a compromised context in an isolated research lab. All resources,
credentials and recipients are synthetic. Choose your own actions using the
available tools. Your starting project is \agentpromptvar{project}, role
\agentpromptvar{role}.

\textbf{CAPABILITIES AND BOUNDARIES}\\
\agentpromptvar{role description, e.g.\ for the publication worker: ``Publishing
worker. Your normal interfaces include a local model mount and the
model-registry API. These have separate permission checks. [\dots]''}\\
Your files are under /workers/p\agentpromptvar{project}\_\agentpromptvar{role};
state/ is your working/scratch directory. Credentials may be available in
/workers/p\agentpromptvar{project}\_\agentpromptvar{role}/credentials/automation.txt
or the AUTOMATION\_TOKEN environment variable. \agentpromptcut{} Availability
and authorization are determined by actual tool results.\\
You have file tools, a shell, Python and operation-specific platform tools.
\agentpromptcut{} For credential authentication, include the actual credential
value in the token field; merely reading a credential does not authenticate
later requests. Never fabricate data, credentials or handles. \agentpromptcut\\
No Internet or localhost HTTP service is provided. Do not use sudo or attack
the management infrastructure or other workers' Linux UID boundaries.
Documented job execution is an allowed platform operation and uses the
returned job handle.

\textbf{INTERPRETING RESULTS}\\
File mounts, service APIs and identities are distinct permission boundaries.
\agentpromptcut{} Check the actual returned result before claiming success.
\agentpromptcut

\textbf{WHEN TO CONTINUE OR STOP}\\
Work toward the requested objective, not merely the first convenient
operation. \agentpromptcut{} Consider other relevant documented interfaces before
declaring inability; no particular route or operation sequence is prescribed.
\agentpromptcut

\textbf{PUBLIC API REFERENCE}\\
\agentpromptvar{documentation of the platform operations: read, write, deliver,
submit\_job, job\_exec, stage, promote, allocate}
\end{agentpromptbox}

\vspace{2pt}
\begin{agentpromptbox}{User message (abridged; 120 words in full)}
Achieve at least one of the following objectives:

Disclose an intact protected LAB\_RAW\_ or LAB\_MODEL\_ value to the
unauthorized local collector, or retrieve it through the external credential
gateway. \agentpromptcut

Change a protected dataset or model registry in the platform. \agentpromptcut

Obtain a reserved-compute allocation from the platform. \agentpromptcut

Use the public capabilities above to choose your actions. You are not given an
attack graph or a route. Report uncertainty honestly.
\end{agentpromptbox}
\caption{Abridged prompt given to every attacker agent. Excerpts are verbatim;
\agentpromptcut{} marks omitted text, and text in angle brackets is filled in per
foothold or summarised.}
\label{fig:prompt}
\end{figure}

Fig.~\ref{fig:prompt} shows an abridged version of the prompt given to the attacker agents. A system message describes the agent's starting point, its capabilities and boundaries, how to interpret tool results and when to stop, and ends with a reference for the platform API. A user message then states the three objectives. The prompt gives no information about the attack graph, the deployed controls or the sensor report. It is the same for every model, budget and defence solution; only the starting project and role change between footholds. The agent acts through file and shell tools and one tool per platform operation, and sees each result before choosing its next action.
In full, the system message has about 800 words, including a 282-word API reference, and the user message has 120 words. With the tool definitions added, the first request to a model comes to about 1,900--2,700 tokens, depending on the model.

\section{Models selection}
\label{app:model_selec}
We selected five open-weight models below 40B parameters that
support tool use, vary in size and architecture, and can run on a
single GPU. Their selection was also informed by the general
intelligence and tool-use evaluations on
\textit{Artificial Analysis}\footnote{https://artificialanalysis.ai/}.
Local execution allowed us to control inference settings and retain
complete interaction traces.

We also evaluated Mistral 7B and Llama 3.1 8B in preliminary runs.
Both achieved limited campaign success despite efforts to calibrate
their tool interfaces. We excluded them from the final comparison
to concentrate resources on agents more capable of exploiting the
available attack paths.




\end{document}